\documentclass[reprint,onecolumn,amsmath,amssymb,aps,superscriptaddress,floatfix]{revtex4-2} 

\usepackage{graphicx}
\usepackage{dcolumn}
\usepackage{bm}
\usepackage{hyperref} 
\usepackage{amsmath}
\usepackage[normalem]{ulem}
\usepackage{mathrsfs}
\usepackage{xcolor}
\usepackage{siunitx}

\makeindex

\begin{document}

\preprint{APS/123-QED}

\title{Deblurring triple-differential yields and flow observables in Heavy Ion Collisions}

\author{Jeonghyeok Park}
\affiliation{Department of Physics and Center for Extreme Nuclear Matters (CENuM), Korea University, Seoul $02841$, Republic of Korea}
\author{Pawel Danielewicz}
\email{daniel@frib.msu.edu}
\affiliation{Facility for Rare Isotope Beams (FRIB) and Department of Physics and Astronomy, Michigan State University, East Lansing, MI $48824$, USA}
\author{Mizuki Kurata-Nishimura}
\affiliation{RIKEN Nishina Center, Hirosawa $2$-$1$, Wako, Saitama $351$-$0198$, Japan}
\author{Zbigniew Chajecki}
\affiliation{Department of Physics, Western Michigan University, Kalamazoo, MI $49008$, USA}
\author{Byungsik Hong}
\affiliation{Department of Physics and Center for Extreme Nuclear Matters (CENuM), Korea University, Seoul $02841$, Republic of Korea}
\author{TadaAki Isobe}
\affiliation{RIKEN Nishina Center, Hirosawa $2$-$1$, Wako, Saitama $351$-$0198$, Japan}
\author{Masanori Kaneko}
\affiliation{RIKEN Nishina Center, Hirosawa $2$-$1$, Wako, Saitama $351$-$0198$, Japan}
\affiliation{Department of Physics, Kyoto University, Kita-shirakawa, Kyoto $606$-$8502$, Japan}
\author{Jung Woo Lee}
\affiliation{Center for Exotic Nuclear Studies, Institute for Basic Science, Daejeon $34126$, Republic of Korea}
\author{William G. Lynch}
\affiliation{Facility for Rare Isotope Beams (FRIB) and Department of Physics and Astronomy, Michigan State University, East Lansing, MI $48824$, USA}
\author{Jovanie Nkouakep}
\affiliation{Facility for Rare Isotope Beams (FRIB) and Department of Physics and Astronomy, Michigan State University, East Lansing, MI $48824$, USA}
\author{ManYee Betty Tsang}
\affiliation{Facility for Rare Isotope Beams (FRIB) and Department of Physics and Astronomy, Michigan State University, East Lansing, MI $48824$, USA}

\collaboration{S$\pi$RIT Collaboration}
\noaffiliation

\begin{abstract}
Transient compression in collisions of comparable-size nuclei drives collective outward flow sensitive to the nuclear equation of state. However, measured particle distributions are distorted by finite-multiplicity fluctuations, limited acceptance, detection inefficiencies, and imperfect reaction-plane resolution. Conventional analyses address these limits via azimuthal expansions chosen largely for mathematical convenience rather than dynamical fidelity. Here, we construct reaction-plane-aligned event ensembles and apply a Richardson--Lucy deblurring algorithm—adapted from astronomy—to simultaneously correct for reaction-plane uncertainty and detector distortions. Applied to $\mathrm{^{108}Sn + ^{112}Sn}$ collisions at $270\,\text{MeV/nucleon}$, this approach reconstructs high-fidelity triple-differential distributions whose physical features are directly visible and support reliable extraction of conventional and higher-order flow observables. Away from midrapidity, spectra peak off the beam axis, and squeeze-out persists up to projectile rapidity while intensifying away from midrapidity.
\end{abstract}

\maketitle


Determining the nuclear equation of state (EoS) at supranormal densities ($>\!\rho_0$) is a foundational challenge connecting heavy-ion collisions (HICs) to the structure of a neutron star~\cite{Aidala1, Sorensen1, Wolter1}. While astrophysical observations constrain the highest-density behavior~\cite{Abbott1, Abbott2, Gendreau1, Miller1, Riley1, Riley2}, laboratory experiments also provide controlled access by varying beam energies and impact parameters~\cite{Tsang1, Estee1, tsang2, huth1}. When nucleon-nucleon (NN) center-of-mass velocities exceed the cold nuclear-matter sound speed ($c_s \approx 0.17 \, c$), strong compression in the nuclear overlap region imprints pressure gradients onto the emitted particle distributions. Measuring triple-differential cross-sections relative to the reaction plane can reveal the most comprehensive signature of nuclear pressure and the EoS. To fully exploit these three-dimensional yields, analyses must go beyond azimuth-integrated flow moments ($v_1$ and $v_2$)~\cite{Voloshin1, Danielewicz1, Kohley1, Russotto1, Danielewicz2, Cozma1, Ono1} to access previously obscured dynamics.

Finite reaction-plane resolution~\cite{Poskanzer1} and apparatus limitations universally hinder extraction of higher-order moments of these three-dimensional distributions. To address this, we adopt a generalized data-analysis strategy: we group collision events of identical centrality into an ensemble with experimentally determined reaction-plane directions, then correct the resulting distortions from apparatus effects and reaction-plane misalignment using the Richardson–Lucy (RL) deblurring algorithm~\cite{Richardson1, Lucy1}. By comparing simulated system breakup relative to the reaction plane with detector acceptance, we obtain complete three-dimensional momentum-space information, offering a robust paradigm for experiments where experimental resolution limits fully differential observables.

We apply this framework to data measured at the Radioactive Isotope Beam Factory (RIBF) using the S$\pi$RIT Time Projection Chamber (TPC)~\cite{Barney1, estee2, Isobe1, Lee1, Tangwancharoen1, Tangwancharoen2, tsang3} inside the SAMURAI superconducting dipole magnet~\cite{Kobayashi1, Otsu1} (see~\cite{Barney1, Tangwancharoen1, Isobe1} for setup details). Here, we examine $^{108}\text{Sn} + ^{112}\text{Sn}$ collisions at $270\,\text{MeV/nucleon}$ ($\sqrt{s_{NN}} = 2008 \, \text{MeV}$), identifying charged particles with $A\le 4$ via magnetic rigidity and specific energy loss ($dE/dx$). We select mid-central events ($1.6 \, \text{fm} \! <\!  b \! < \! 3.9 \, \text{fm}$) via a charged-particle multiplicity cut of $46 \! < \! M \! < \! 55$~\cite{Kaneko1}, and restrict analysis to rapidities $y^*/y_B^* \! > \! -0.5$ (with $y^*$ the nucleon-nucleon c.m.\ rapidity and $y_B^*$ the beam rapidity) to avoid high track densities, short tracks, and signal saturation at very low momenta.


Reconstructing accurate triple-differential yields relative to the reaction plane, $d^3N/dy^* d^2p^{\perp 2}$, is the primary goal of HIC yield deblurring. Building on our initial RL formulation~\cite{Danielewicz3} and proof-of-principle study~\cite{Danielewicz4}, we analyze a heavier system with three orders of magnitude higher statistical precision at energies where stronger dynamical effects are expected, while adding an explicit efficiency filter for experimental acceptance.

Leveraging the TPC’s high momentum-vector resolution for momenta perpendicular to the magnetic field, we mapped species-dependent efficiencies across rapidity and transverse momentum in these azimuthal directions via Monte Carlo embedding ~\cite{Anderson1}. We generated simulated particles across rapidity and transverse momentum, digitized them into tracks, and embedded them into experimental events; their survival probability through the full analysis chain yields the detection efficiency of each particle type for all analyzed momentum values. Because collision events physically populate all azimuths uniformly, we used a combination of these efficiencies and data to find efficiencies across all azimuthal angles using centrality-matched events.

\begin{figure*}[!hptb]
\includegraphics[width=1.0\linewidth]{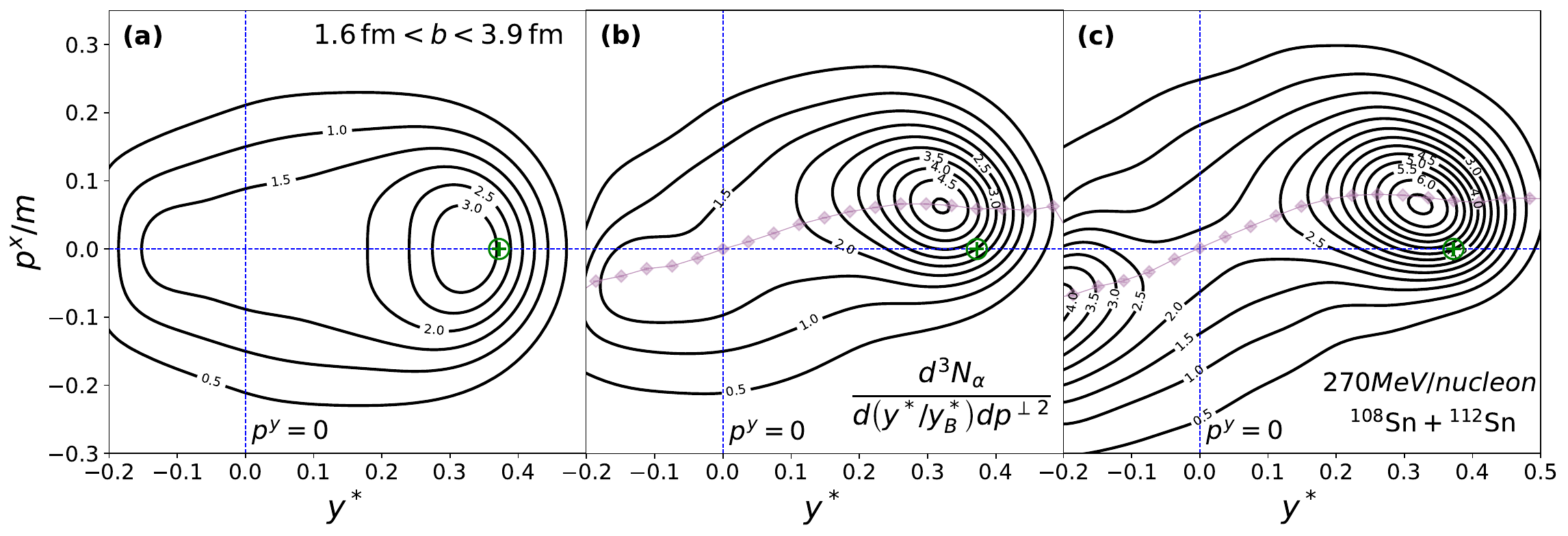}
\caption{Contour plots of $\alpha$-particle triple-differential yields in the $y^*$ vs.\ $p^x/m$ plane for $270\,\text{MeV/nucleon}$ $\rm ^{108}Sn + ^{112}Sn$ collisions ($y^* < -0.2$ omitted due to TPC coverage limits). Green circled crosses mark beam rapidity ($y^*_B = 0.37$), and connected violet circles show mean transverse momentum components $\langle p^x \rangle/m$. (a)~Data without reaction-plane determination, yielding an azimuthally averaged pattern. (b)~Data relative to the estimated $\mathbf{Q}$-vector reaction plane. (c)~Deblurred results corrected for reaction-plane uncertainty and detector inefficiency, separating target- and projectile-like regions.}
\label{fig:pxvsy}
\end{figure*}


The first deblurring input is the measured (blurred) triple-differential yield relative to the estimated event reaction-plane vector $\mathbf{Q}$~\cite{Danielewicz5, Danielewicz3, bilandzicFlowAnalysisCumulants2011}:
\begin{equation}
\label{eq:Q_vec}
\mathbf{Q} = \sum_{\mu}{\omega_{\mu} \mathbf{p}^{\perp}_{\mu} } \, ,
\end{equation}
summing over event particles with transverse-momentum weights $\omega_{\mu}$. We exclude the particle under study from $\mathbf{Q}$ to avoid autocorrelation. For azimuthally asymmetric detectors, standard flattening~\cite{Barrette1, Mizuki1} applies minor directional corrections to $\mathbf{Q}$ and reduces apparatus-induced blur.

The second input is the set of blurring matrices mapping true yields $d^3N/dy^* d^2p^{\perp 2}$ to observed distributions in the $\mathbf{Q}$-vector frame~\cite{Danielewicz3}. Derived from event simulations using restored yields, these matrices incorporate detector acceptance and replicate the experimental reaction-plane estimation. This assumes, as in conventional flow analyses, that azimuthal correlations originate from event-level correlations with the reaction plane~\cite{Danielewicz6, Voloshin1, Poskanzer1}—an assumption supported here by consistent deblurring results (with varying uncertainties) across $\mathbf{Q}$-vector weighting choices.


To optimize reaction-plane estimation in simulations, we initialize deblurring using conventional weights $\omega_\mu = \operatorname{sgn}(y_\mu^*)$ in $\mathbf{Q}$~\cite{Danielewicz5}, then switch during iteration to weights derived as optimal in the central limit for $\mathbf{Q}$ relative to the reaction plane~\cite{danielewiczEffectsCompressionCollective1995}: $\omega = \langle p^x \rangle/(\langle p^{\perp 2}\rangle - \langle p^x \rangle^2)$, evaluated per species and $y^*$ bin with $x$ in the reaction plane.

Fig.~\ref{fig:pxvsy} illustrates the effects of blurring and deblurring on $\alpha$-particle triple-differential yields in the plane of rapidity, $y^*$, and the in-plane transverse momentum component, $p^x$. From left to right, panels~(a), (b), and (c) progressively show the steps required to overcome experimental and instrumental distortions and extract the underlying collision dynamics. Panel~(a) shows the yield without reaction-plane determination, where the random azimuthal orientation reduces the distribution, up to a normalization factor, to the double-differential yield in $y^*$ and $p^\perp$. Panel~(b) shows the yield referenced to the estimated reaction plane from $\mathbf{Q}$ in Eq.~\eqref{eq:Q_vec} set parallel to the page; although still smeared by finite reaction-plane resolution, the dynamics of in-plane transverse flow become apparent. Finally, panel~(c) shows the deblurred distribution, where the underlying features emerge far more clearly than in panel~(b). Visual inspection confirms that deblurring removes the smearing from limited reaction-plane resolution and compensates for reduced detector efficiency in the backward NN hemisphere and elsewhere, yielding a clear separation between projectile and target contributions and restoring consistency between the backward and forward NN hemispheres.

Deblurring starts from an initial guess for the restored yields in Fig.~\ref{fig:pxvsy}(c)—typically taking the blurred yields in Fig.~\ref{fig:pxvsy}(b)—and iteratively refines them via the RL procedure until the blurred data, restored yields, and detector mapping matrices are mutually consistent. The efficiency-corrected deblurred yields can then be compared directly with theory; additional procedural details are in the Supplemental Material~\cite{supp}. Away from $y^* = 0$ in Fig.~\ref{fig:pxvsy}(c), yields peak at nonzero $p^x$ rather than along the beam axis, extending an earlier low-statistics observation~\cite{Danielewicz4}.

\begin{figure}[!hptb]
\centering{\includegraphics[width=.5\linewidth]{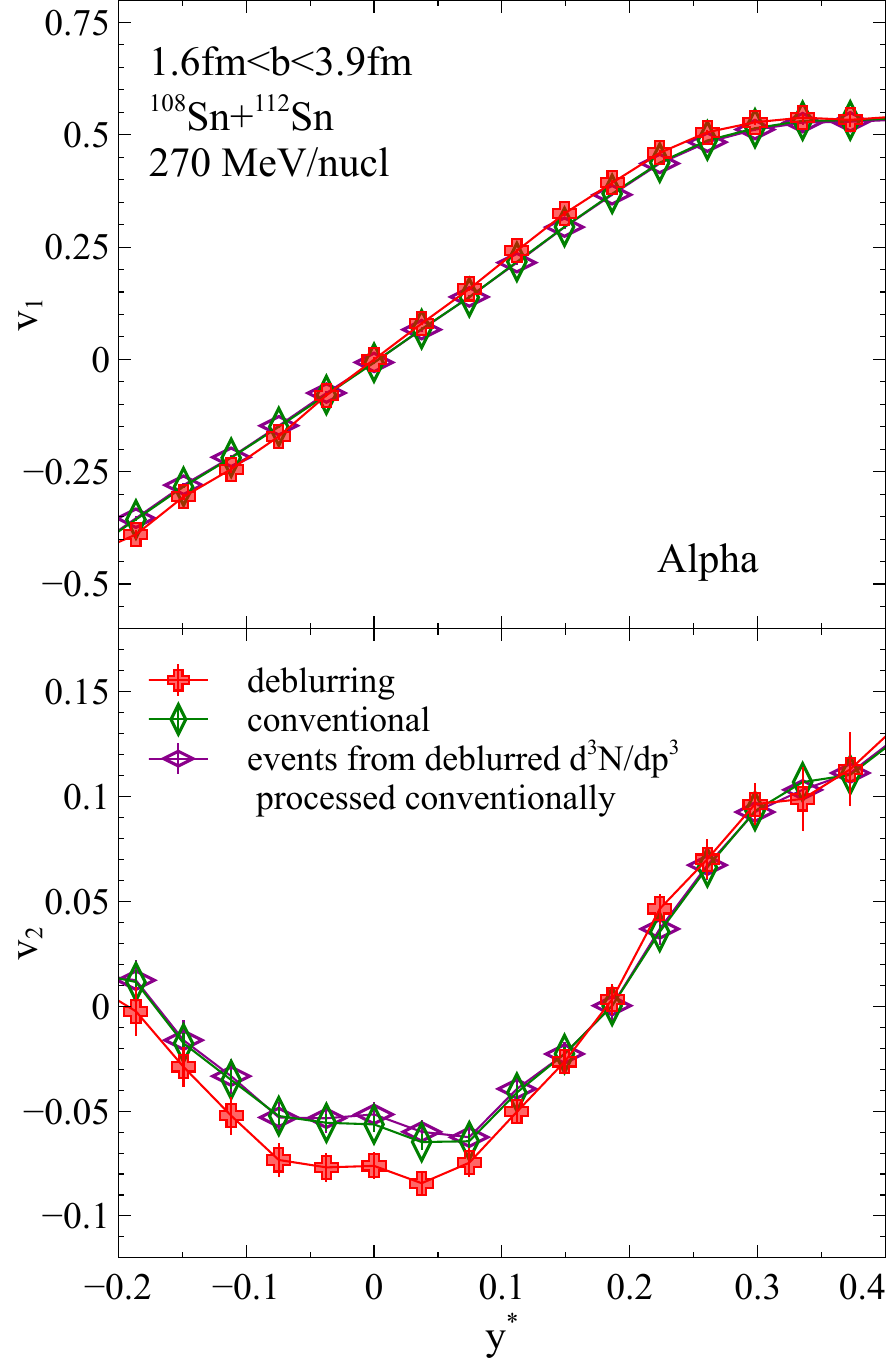}}
\caption{$\alpha$-particle flow coefficients ($v_1$ and $v_2$) versus rapidity $y^*$ for $270\,\text{MeV/nucleon}$ $\rm ^{108}Sn + ^{112}Sn$ collisions, comparing deblurring (red crosses), conventional analysis~\cite{Mizuki1} (green vertical diamonds), and conventional analysis applied to simulated events from deblurred yields (purple horizontal diamonds).}
\label{fig:flow_alpha}
\end{figure}

Figure~\ref{fig:flow_alpha} compares $\alpha$-particle directed and elliptic flow, $v_1$ and $v_2$ with $v_n = \langle \cos(n\phi) \rangle$ relative to the true reaction plane azimuth $\phi$, as functions of $y^*$. While $v_1$ from conventional analysis (green vertical diamonds)~\cite{Mizuki1, Poskanzer1} and deblurring (red crosses) agree within uncertainties, $v_2$ near midrapidity differs markedly due to azimuthally nonuniform TPC inefficiencies—largest parallel or antiparallel to the magnetic field where momentum reconstruction degrades—inducing quadrupole distortions that affect $v_2$ more than $v_1$.

Although conventional analyses use flattening to reduce instrumental effects~\cite{Barrette1, Poskanzer1, Mizuki1}, simulations show that flattening improves reaction-plane estimation while retaining a coupling between reaction-plane resolution and event orientation already present before flattening, driving a discrepancy between conventionally determined  $v_2$ and $v_2$ from restored $d^3N/dp^3$. Near midrapidity (bottom panel of Fig.~\ref{fig:flow_alpha}), the deblurred $v_2$ is roughly $50\%$ more negative than the conventional result; processing simulated events drawn from the deblurred $d^3N/dp^3$ conventionally (purple horizontal diamonds) reproduces the biased conventional trend. Full removal of detector distortions via flattening would require convergence between conventional and direct $d^3N/dp^3$ extractions of $v_2$. Because dipole distortions are small in this experimental setup, flattening alone suffices when extracting $v_1$.

These comparisons indicate that properly accounting for detector distortions via deblurring helps unlock the dynamical information encoded in $v_2$. Furthermore, deblurring provides a direct, robust route to accurate triple-differential yields. While such yields can also be reconstructed by combining high-order azimuthal Fourier coefficients, as implicitly demonstrated by the HADES Collaboration for protons in Au+Au collisions at $1.23\,\text{GeV/nucleon}$~\cite{HADES1}, it is unclear why those expansions would converge rapidly, avoid inflated errors or heavy statistical demands, or guarantee positive definiteness.

\begin{figure}[!hptb]
\includegraphics[width=.65\linewidth]{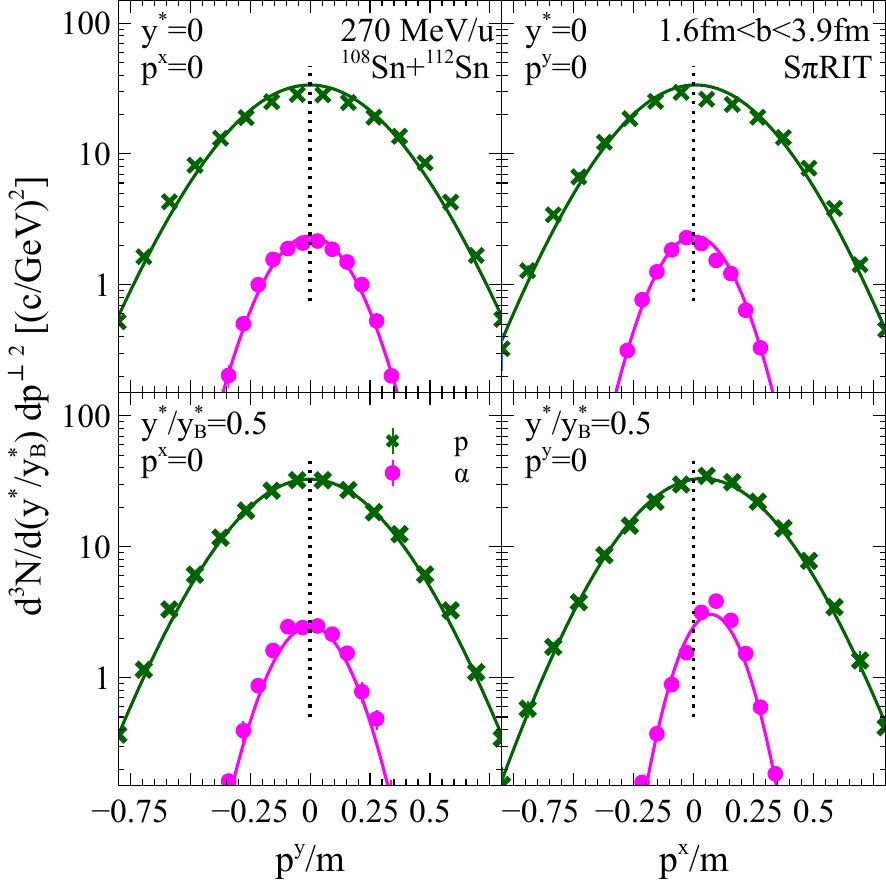}
\caption{Transverse momentum distributions of protons (crosses) and $\alpha$-particles (circles) at $y^* = 0$ (top) and $y^* = 0.5 \, y^*_B$ (bottom) versus out-of-plane ($p^y/m$ at $p^x = 0$, left) and in-plane ($p^x/m$ at $p^y = 0$, right) momenta. Curves show anisotropic thermal-model fits to the 2D triple-differential yields at fixed $y^*$ with Eq.~\eqref{eq:thermal}.}
\label{fig:4panel}
\end{figure}
\begin{figure}[!hptb]
\includegraphics[width=.5\linewidth]{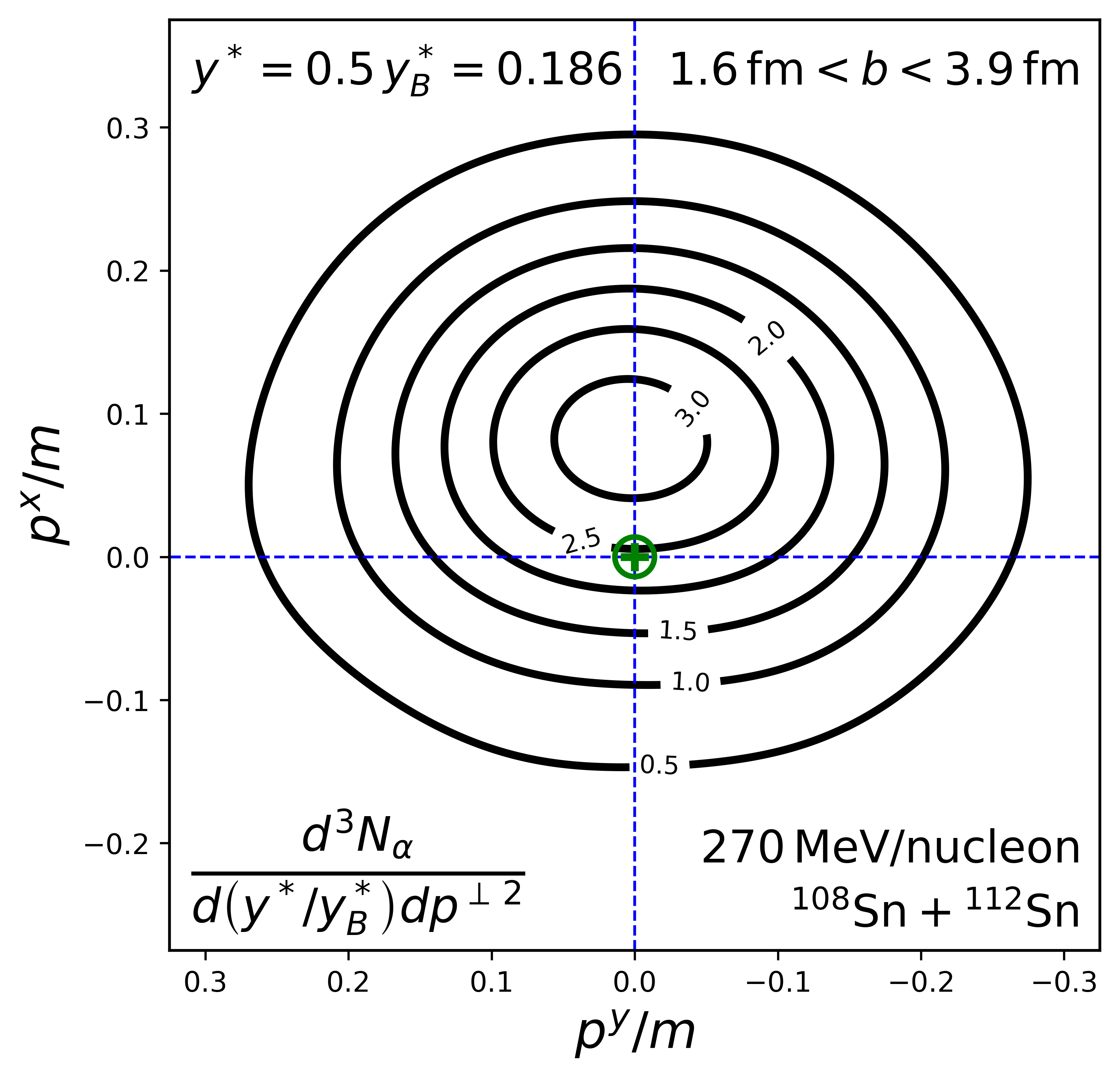}
\caption{Contour plot of $\alpha$-particle triple-differential yields in the $p^y/m$ vs.\ $p^x/m$ plane for $270\,\text{MeV/nucleon}$ $\rm ^{108}Sn + ^{112}Sn$ collisions. The green circled cross marks the beam axis ($p^\perp = 0$) pointing out of the plane, matching the coordinate handedness and $p^x$ orientation in Fig.~\ref{fig:pxvsy}.}
\label{fig:pxvspy}
\end{figure}

Deblurring overcomes reaction-plane and magnetic-field resolution limits, revealing key features in proton and $\alpha$-particle transverse-momentum spectra at $y^* = 0$ and $y^* = y_B^*/2$ (Fig.~\ref{fig:4panel}). Comparing out-of-plane ($p^y/m$ at $p^x = 0$) and in-plane ($p^x/m$ at $p^y = 0$) spectra shows systematically broader out-of-plane distributions, reflecting squeeze-out~\cite{Reisdorf1} that is more pronounced for $\alpha$ particles than for protons. Rather than being confined to midrapidity, squeeze-out persists and strengthens at $y^* = y_B^*/2$ (Fig.~\ref{fig:4panel}), as also seen in the transverse-plane $\alpha$-particle distribution at $y^* = y_B^*/2$ (Fig.~\ref{fig:pxvspy}). Standard Fourier expansions~\cite{Poskanzer1} obscure this off-midrapidity behavior, giving $v_2 \simeq 0$ at $y^* = y_B^*/2$ (Fig.~\ref{fig:flow_alpha}) because the in-plane sideward boost and out-of-plane squeeze-out cancel (cf.\ Figs.~\ref{fig:pxvsy}, ~\ref{fig:4panel}, and ~\ref{fig:pxvspy}).

\begin{figure}[!hptb]
\includegraphics[width=.5\linewidth]{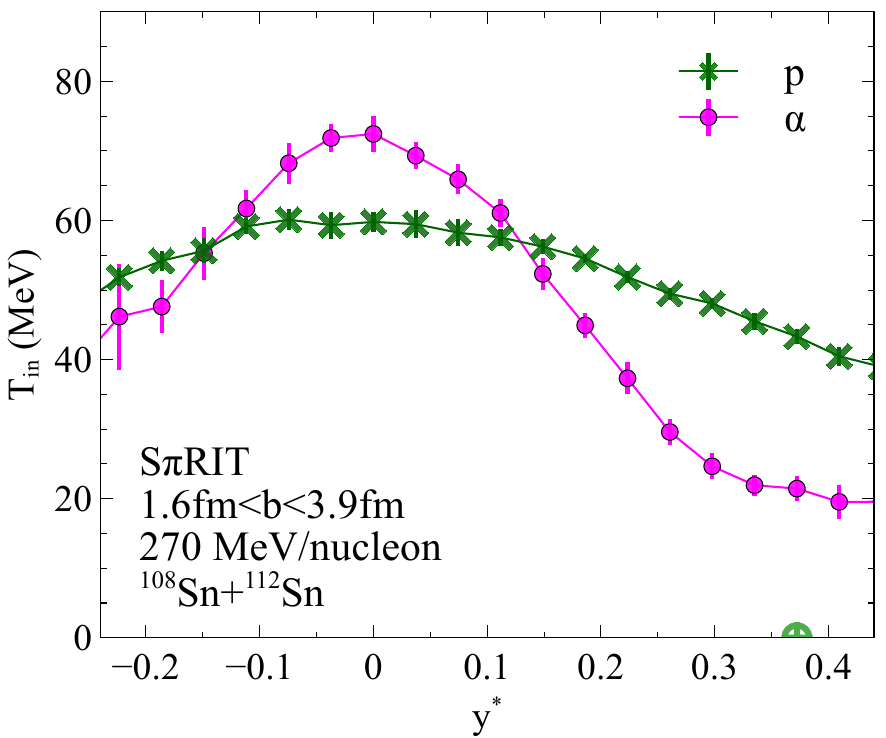}
\caption{In-plane spectral temperature of protons (crosses) and $\alpha$-particles (circles) versus rapidity $y^*$ in the frame of the apparent source for $270\,\text{MeV/nucleon}$ $\rm ^{108}Sn + ^{112}Sn$ collisions.  The half-obscured circled cross marks the beam rapidity.}
\label{fig:Tin}
\end{figure}

The roughly Gaussian transverse spectra observed on a logarithmic scale at different rapidities, such as in Fig.~\ref{fig:4panel}, are reproduced within a $20\%$ relative rms error by an anisotropic thermal-source model for either species at a given rapidity:
\begin{equation}
\label{eq:thermal}
\frac{d^3 N}{d y^* \, dp^{\perp 2}}
= {\mathcal A}_s \, \frac{E_\perp}{E_\perp^*} \,
\exp{\bigg(-\frac{E_\perp^* - m}{T(\phi^*)}\bigg)}
\approx {\mathcal A}_s \,
\exp{\bigg(-\frac{(p^x - m v_s)^2}{2m \, T_{in}}
- \frac{p^{y2}}{2m \, T_{out}}\bigg)}\, ,
\end{equation}
with in-plane source velocity $v_s$, laboratory and source-frame transverse energies $E_\perp$ and~$E_\perp^*$, respectively, and relativistic angle-dependent spectral temperature $T(\phi^*) = T_s/(1 + t_2 \,\cos{2 \phi^*})$,  where $t_2$ is an azimuthal quadrupole anisotropy parameter.  Because it depends on~$\phi^*$, $T$ differs from a thermodynamic temperature, as it also incorporates collective transverse expansion. In the nonrelativistic limit on the right-hand side of \eqref{eq:thermal}, this yields $T_{in} = T_s/(1+t_2)$ in-plane and $T_{out} = T_s/(1-t_2)$ out-of-plane, while $T_s$ is the temperature at intermediate angles, $\phi^*\!\! =\! \pm \ang{45}$ and $\pm \ang{135}$. Due to the squeeze ($t_2 \gtrsim 0$), the minimum spectral temperature occurs in-plane at every rapidity.  The temperatures $T_s$, $T_{out}$, and $T_{in}$ vary with rapidity much more strongly for $\alpha$-particles than for protons (Fig.~\ref{fig:Tin}), consistent with $\alpha$-particles at a given rapidity sampling emission regions more tightly focused in local velocity—a behavior that also aligns with the parabolic correlation between rapidity and local excitation energy expected for sources formed from varying projectile-to-target nucleon ratios~\cite{hufnerRowsRowsTheory1977, gossetCalculationsNuclearFirestreak1978, rybickiRapidityDistributionsPions2019}. Owing to this tighter focus, $\alpha$-particles may track decompressing dense matter more cleanly than protons and probe spatial structure in the impact-parameter plane away from midrapidity.  At midrapidity, the minimum-over-azimuth temperature $T_{in}$ reaches $59.8 \pm 1.4\,\text{MeV}$ for protons and $72.4 \pm 2.6\,\text{MeV}$ for $\alpha$-particles—well above the $\sim\! 37\,\text{MeV}$ expected from full participant-nucleon thermalization, challenging transport models without dynamic cluster production. The anisotropy parameter $t_2$ also varies with rapidity but remains above $0.103$ for $\alpha$-particles across $0 < y^* < y^*_B$, confirming persistent squeeze-out across rapidities.

Viewed on a linear scale (Fig.~\ref{fig:pxvspy}), transverse-plane distributions show systematic departures from anisotropic Gaussian shapes: constant-yield contours near the apparent emission source are flatter toward the beam axis than away from it, with similar features off-midrapidity in the backward hemisphere.


In summary, we have presented a Richardson--Lucy deblurring framework that corrects heavy-ion collision observables for limited detector acceptance, nonuniform efficiency, and reaction-plane resolution uncertainties. Applying this method to $\mathrm{^{108}Sn + ^{112}Sn}$ collisions at $270\,\text{MeV/nucleon}$ measured with the S$\pi$RIT-TPC directly reconstructs high-fidelity three-dimensional momentum distributions for protons and $\alpha$-particles, allowing key dynamical features to be identified by visual inspection.

This approach shows that squeeze-out persists at forward rapidity. In addition, we extract rapidity- and azimuth-dependent transverse temperatures, and the results indicate that the minimum over-azimuth midrapidity temperatures $T_{in}$ vastly exceed those expected from complete nucleon-dominated thermalization.  We also find that conventional $v_2$ near midrapidity can be strongly affected by azimuth-dependent detector artifacts. By reducing resolution and efficiency barriers, this work opens a direct route to fully differential reaction-plane observables and higher-order harmonics ($v_3, v_4, v_5$) extracted from restored yields, as efforts tighten constraints on dense nuclear matter~\cite{HADES1, Sorensen1}.

Supplemental Material is available here~\cite{supp}.

The authors acknowledge helpful discussions with Oleh Savchuk. This work was supported by the National Research Foundation of Korea under Grant Nos.\ 2018R1A5A1025563, RS-2024-00436392, and RS-2024-00333673, by the U.S. National Science Foundation under Grant Nos.\ PHY-2209145, PHY-2514987, and PHY-2110218, by the U.S.\ Department of Energy Office of Science Grant No.\ DE-SC0019209, by the Japanese MEXT KAKENHI (Grant-in-Aid for Scientific Research on Innovative Areas) Grant No.\ 24105004, and by the Korean Institute for Basic Science Grant No.\ IBS-R031-D1. The HOKUSAI GreatWave system at RIKEN provided computing resources for this analysis.

\bibliographystyle{apsrev4-2}
\bibliography{references.bib}

\setcounter{equation}{0}
\setcounter{figure}{0}
\setcounter{table}{0}

\renewcommand{\theequation}{S\arabic{equation}}
\renewcommand{\thefigure}{S\arabic{figure}}
\renewcommand{\thetable}{S\arabic{table}}

\clearpage
\begin{widetext}
\begin{center}
\textbf{\large Supplemental Material: Deblurring triple-differential yields and flow observables in Heavy Ion Collisions}
\label{sec:supplemental}
\end{center}
\end{widetext}
\setcounter{page}{1}

\section*{Triple-differential yields} \label{sec:3dyield}

When two nuclei collide at sufficiently high incident energy, their nucleonic matter merges, compresses, deforms, expands, and disintegrates into charged and neutral particles. Because transverse overlap varies with impact parameter, the size of the compressed zone—and thus collision violence and particle multiplicity—varies with impact parameter, making multiplicity a useful impact-parameter estimator. Participant nucleons swept into the compressed zone tend to emit particles near midrapidity and wide center-of-mass angles, though spectator nucleons near beam and target rapidities can shadow emission. Final charged-particle momentum spectra encode pressures built up in the compressed zone and their dynamical role; extracting that signal cleanly requires separating participant and spectator emission without instrumental bias.

Transport theory models this evolution from initial conditions, elementary cross sections, and the nuclear equation of state (EoS) governing internal pressure. For impact-parameter vector $\mathbf{b}$, transport calculations produce multiplicities, reaction-plane-correlated emission patterns, flow moments, and triple-differential distributions. Comparing predictions across EoS choices and transport parameters against data helps constrain the nuclear EoS and informs dense astrophysical systems such as neutron-star interiors.

To characterize azimuthal emission relative to the reaction plane, conventional flow analyses~\cite{Poskanzer1} use beam-aligned cylindrical coordinates and expand species-dependent triple-differential yields in azimuthal Fourier harmonics:
\begin{equation}
\label{eq:Triple}
\frac{d^3 N}{p^{\perp} dp^{\perp} \, dy \, d\phi} = \frac{d^2 N}{2 \pi \, p^{\perp} dp^{\perp} \, dy} \, \Big(1 + 2 \sum_n v_n \, \cos{n \phi} \Big) \, .
\end{equation}
Here, $N$ is the average yield in the distribution, $p^{\perp}$ is transverse momentum, and $\phi = \phi_{\text{lab}} - \Psi_{\text{RP}}$ is the particle azimuth relative to the true reaction-plane angle $\Psi_{\text{RP}}$ in the laboratory frame. The Fourier coefficients satisfy
\begin{equation}
v_n = \langle \cos{n\phi} \rangle \, ,
\end{equation}
averaged at fixed $(p^{\perp}, y)$ and directly accessible in transport simulations where $\mathbf{b}$ is known.

In experiments, the reaction plane is estimated using an observable such as the flow vector $\mathbf{Q}$~\cite{Danielewicz5}:
\begin{equation}
\label{eq:Qvec}
\mathbf{Q} = \sum_{\mu}{\omega_{\mu} \mathbf{p}^{\perp}_{\mu} } \, ,
\end{equation}
summing over detected charged particles with weights $\omega_{\mu}$ typically positive forward of center-of-mass midrapidity and negative backward. Relative to the estimated reaction-plane angle $\Psi_{\text{RP}}'$ from $\mathbf{Q}$, the observed triple-differential distribution is
\begin{equation}
\frac{d^3 N}{p^{\perp} dp^{\perp} \, dy \, d\phi'} = \frac{d^2 N}{2 \pi \, p^{\perp} dp^{\perp} \, dy} \, \Big(1 + 2 \sum_n v_n' \, \cos{n \phi'} \Big) \, ,
\end{equation}
with azimuthal angle
\begin{equation}
\label{eq:phi_angles}
\phi' = \phi_{\text{lab}} - \Psi_{\text{RP}}' = \phi + \Psi_{\text{RP}} - \Psi_{\text{RP}}' \, .
\end{equation}
The particle of interest is excluded from Eq.~\eqref{eq:Qvec} when forming $\Psi_{\text{RP}}'$ to avoid autocorrelation. Without detector distortions and at sufficient statistics, the apparent $v_n'$ relate to true $v_n$ via
\begin{equation}
\label{eq:vn'vn}
v_n' = \langle \cos{n(\phi+ \Psi_{\text{RP}} - \Psi_{\text{RP}}')} \rangle
= \langle \cos{n ( \Psi_{\text{RP}} - \Psi_{\text{RP}}') } \rangle \, v_n \, .
\end{equation}
By the central limit theorem, $\mathbf{Q}$ relative to the true reaction plane follows a shifted Gaussian, giving an analytic resolution distribution $\mathcal{P}(\Psi_{\text{RP}}'|\Psi_{\text{RP}})$~\cite{Poskanzer1, Danielewicz3} that allows straightforward renormalization of statistical reaction-plane fluctuations. No general procedure corrects $v_n'$ for arbitrary detector azimuthal distortions to recover $v_n$, though empirical flattening~\cite{Barrette1, Poskanzer1} works when distortions are weak.

\section*{Deblurring}

Rather than extracting azimuthal expansion coefficients of reaction-plane-referenced distributions, we reconstruct the distribution itself by treating $dN/d\phi \longrightarrow dn/d\phi'$ as a blurring mapping. This captures both (1) misalignment between estimated and true reaction planes and (2) finite, kinematically dependent detection efficiency, which makes $dn/d\phi'$ integrate to a smaller yield than $dN/d\phi$:
\begin{eqnarray}
\label{eq:2effects}
    \frac{dn}{d\phi'} & = \int d\phi \, d\Psi_{RP} \, {\mathcal P}(\Psi_{RP}'|\Psi_{RP}) \, {\mathcal E}(\phi_{lab}) \, \frac{dN}{d\phi}
 \equiv \int d\phi \, {\mathcal P}(\phi'|\phi) \, \frac{dN}{d\phi}  \, ,
\end{eqnarray}
where $\mathcal{E}$ is the detection efficiency, non-azimuthal kinematic variables are suppressed, and ${\mathcal P}(\phi'|\phi)$ is the probability density of registering a particle at $\phi'$ given true azimuth $\phi$ after integrating over reaction-plane orientation.

Without azimuthally dependent detector effects, the central-limit approximation for ${\mathcal P}(\Psi_{RP}'|\Psi_{RP})$—and thus for ${\mathcal P}(\phi'|\phi)$ via Eq.~\eqref{eq:phi_angles}—holds down to multiplicities around $10$ and was used in~\cite{Danielewicz3, Danielewicz4}. When azimuthal detector anisotropies are present, we use event simulations generated from restored triple-differential yields, alternating simulation updates with deblurring iterations until self-consistency.

\section*{Deblurring Algorithms} \label{sec:algorithm}

Details of the iterative Richardson--Lucy (RL) deblurring procedure appear in Ref.~\cite{Danielewicz3}. For discretized observables, the relation between true-azimuth bin $N_i$ (corresponding to $dN/d\phi$ in bin $i$) and measured bin $n_j$ (corresponding to $dn/d\phi'$ in bin $j$) for a given species, rapidity, and transverse momentum is
\begin{equation}
n_j = \sum_{i}{P_{ji} N_i},
\label{eq:DBL1}
\end{equation}
where the blurring matrix $P_{ji}$ discretizes ${\mathcal P}(\phi'|\phi)$ from Eq.~\eqref{eq:2effects}. Using the complementary probability factor, $N_i$ is updated iteratively from $n_j$ via
\begin{equation}
N^{(r+1)}_i = I_i^{(r)} \sum_{j}{ \frac{n_j}{n^{(r)}_j} } \frac{P_{ji}}{\sum_{j} P_{ji}}  \cdot N^{(r)}_i \, ,
\label{eq:DBL2}
\end{equation}
where $N^{(r)}$ is the restored distribution at iteration $r$, $n^{(r)}$ comes from Eq.~\eqref{eq:DBL1}, and $I_i^{(r)}$ is an optional regularization factor near unity. As noted in Ref.~\cite{Danielewicz3}, $P_{ji}$ depends on $N$, making the blurring nonlinear unlike in optics.

\begin{figure}[!hptb]
\begin{center}
\includegraphics[width=.7\linewidth]{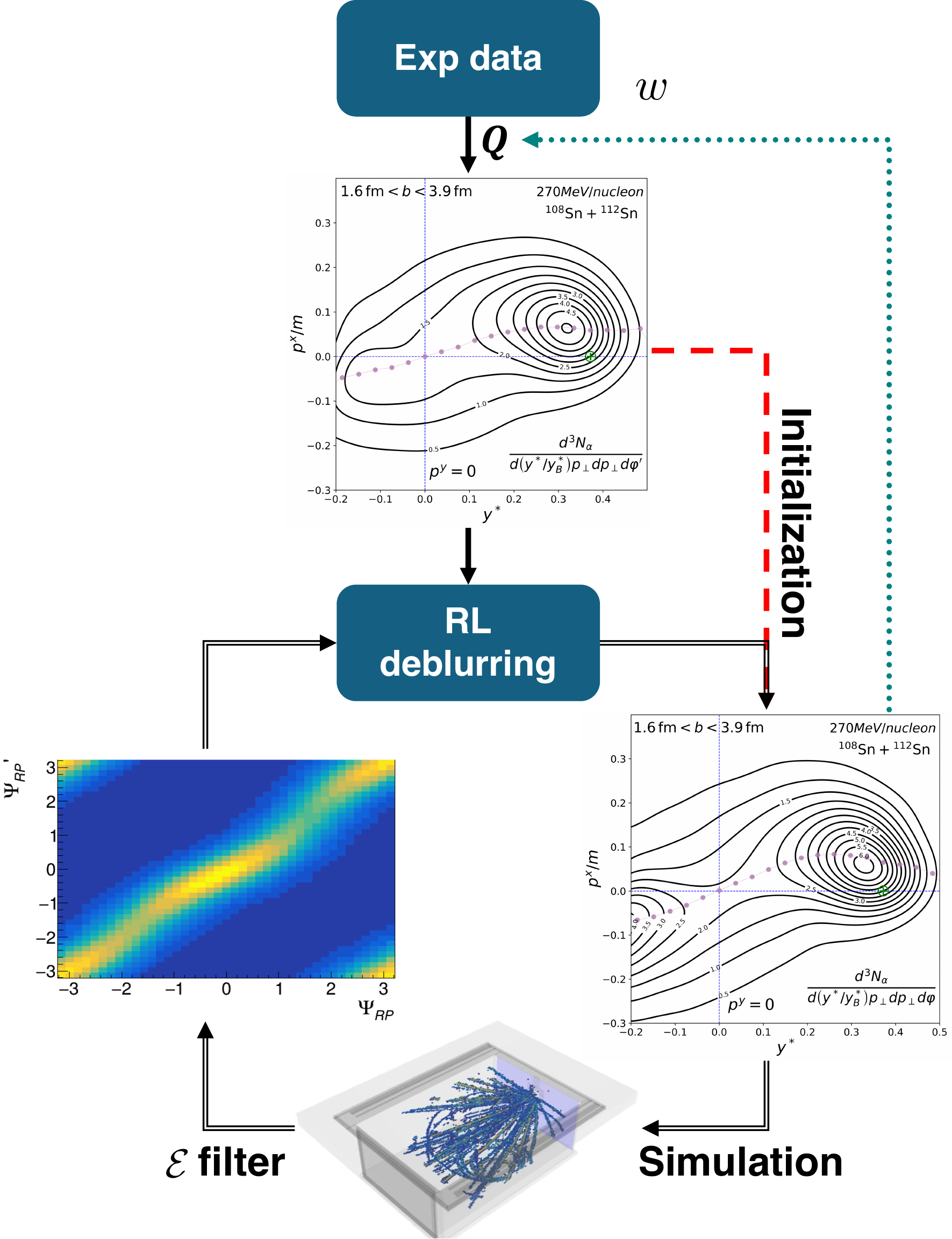}
\end{center}
\caption{Flowchart of the deblurring workflow. First, the experimental triple-differential yield $n$ is formed using $\mathbf{Q}$ with $N$-independent weights, and the blurring matrix is initialized in simulations using $N=n/\overline{\epsilon}$ (where $\overline{\epsilon}$ denotes $\overline{\mathcal E}$). After initial RL restoration, optimal $\mathbf{Q}$ weights form $n$, while updated $N$ and a detailed efficiency filter update the blurring matrix. Cycling continues until convergence.}
\label{fig:flow_chart}
\end{figure}

Figure~\ref{fig:flow_chart} outlines the workflow. To initialize deblurring and form $n_j$, we evaluate $\mathbf{Q}$ in Eq.~\eqref{eq:Qvec} using $A \le 4$ charged particles and weights independent of $N_i$, such as $\omega_\mu = \operatorname{sgn}(y^*_\mu)$, excluding the reference particle to avoid autocorrelation and applying a flattening correction~\cite{Barrette1, Mizuki1} to the $\mathbf{Q}$ angle. For the initial guess $N^{(0)}_j$, we set $N^{(0)}_j = n_j/\overline{\mathcal E}$ with a representative average efficiency $\overline{\mathcal E}$ (or take $N$ from a flow model matching forward multiplicities and sideward-flow strength) and iterate RL at fixed $P_{ji}$ to convergence.

Next, we adopt weights that, in the central-limit regime, minimize the angular spread of $\mathbf{Q}$ relative to the true reaction plane~\cite{danielewiczEffectsCompressionCollective1995}:
\begin{equation}
    \omega = \frac{\langle{p^x}\rangle}{\langle{p^{\perp 2}}\rangle - \langle{p^x}\rangle^2} \, ,
\end{equation}
evaluated per $A \le 4$ species and rapidity bin. In simulations, these weights modestly reduce $\mathbf{Q}$ dispersion beyond the detector-related reduction from flattening~\cite{Barrette1, Mizuki1}. We recompute $n$ with these weights and update $P$ via simulations based on $N$ following Eq.~\eqref{eq:2effects}, sampling simulated events with Poisson statistics from $N$. Cycling through RL restoration and simulation updates in Fig.~\ref{fig:flow_chart} continues until $N$ converges, with the final restored $N$ insensitive to initialization.

Additional technical details follow.

\section*{Technical Details} \label{sec:details}

Discretizing the triple-differential yields balances kinematic resolution against per-bin statistics. In rapidity, we use bins of width $\Delta y = 0.1 \, y_B^*$ centered at $y_k^* = k \, \Delta y$ for integer $k$. In transverse momentum, we use $\Delta p^\perp = 100, 150, 230, 290,$ and $230\,\text{MeV}/c$ for $p$, $d$, $t$, $h$, and $\alpha$, with bin centers $p_i^\perp = (i-0.5) \, \Delta p^\perp$ for positive integer $i$. In azimuth, we vary the bin width with $p^\perp$ to preserve statistics at low $p^\perp$: $\Delta \phi = \pi/{\mathcal N}_i$ with ${\mathcal N}_i = 2, 5, 8, 11,$ and $12$ for $i = 1, 2, 3, 4,$ and $i > 4$, centered at $\phi_j = j \, \Delta \phi$ for integer $-{\mathcal N}_i \le j \le {\mathcal N}_i-1$.

Inversion in RL deblurring is stabilized by inherent positivity and a smoothness prior on the restored image~\cite {Mamba1}. Smoothness enters via the regularization factor $I^{(r)}$ at each iteration, damping null-space growth by suppressing multi-extrema null-space modes~\cite{Dey, Mamba1}:
\begin{equation}
      I_{ijk}^{(r)} = \frac{1}{1+ \lambda \, U_{ijk}^{(r)}} \, ,
\end{equation}
where $i$, $j$, and $k$ label the $p^\perp$, $\phi$, and $y^*$ bins, $\lambda = 0.007$, and $U$ is of order unity:
\begin{equation}
\label{eq:U}
\begin{split}
    U_{ijk}^{(r)} = \, & 0.25 \, \operatorname{sgn}(N_{ijk}^{(r)} - N_{(i-1)j'k}^{(r)})\\ & + 0.25 \, \operatorname{sgn}(N_{ijk}^{(r)} - N_{(i+1)j'k}^{(r)}) \\
    & + 0.5 \, \operatorname{sgn}(N_{ijk}^{(r)} - N_{i(j-1)k}^{(r)})\\ & + 0.5 \, \operatorname{sgn}(N_{ijk}^{(r)} - N_{i(j+1)k}^{(r)}) \\
      & + 0.25 \, \operatorname{sgn}(N_{ijk}^{(r)} - N_{ij(k-1)k}^{(r)})\\ & + 0.25 \, \operatorname{sgn}(N_{ijk}^{(r)} - N_{ij(k+1)k}^{(r)}) \, .\\
\end{split}
\end{equation}
Here, $j'$ denotes the azimuthal bin in the adjacent $p_{i-1}^\perp$ or $p_{i+1}^\perp$ ring whose center $\phi_{j'}$ is closest to $\phi_j$ in ring $i$. Because deblurring acts in separate $(p_i^\perp, y_k^*)$ rings binned in $\phi$, null-space oscillations can appear along $\phi$—addressed by total-variation regularization in the middle two terms of Eq.~\eqref{eq:U}~\cite{Danielewicz3}—as well as across neighboring rings, motivating the smaller weights coupling adjacent $p^\perp$ and $y^*$ bins.

In practice, regularization allows flexibility in form and strength with similar overall results~\cite{Mamba1}, guiding restoration toward a physical solution while introducing a minor systematic shift (trimming physical extrema at roughly the $\lambda$ scale). Because reflection symmetry across the reaction plane naturally creates extrema at $\phi = 0$ and $\pi$, regularization there can be omitted or set closer to unity to reduce bias; likewise, regularization has less impact when yields vary strongly with azimuth or show high contrast within a bin~\cite{Mamba1} (typically at higher $p^\perp$; cf.\ Fig.~\ref{fig:pxvsy}).

Finally, we estimate uncertainties on restored distributions by resampling the input data~\cite{Nzabahimana} and drawing $\lambda$ from a distribution across realizations.

\end{document}